# Strong lattice anharmonicity and band convergence driven p-type thermoelectric performance in layered $CuBiSeI_2$

Manivannan Saminathan[a], Kowsalya Murugan[b], Hern Kim[b], Kathirvel Venugopal[a, *]

[a] Department of Physics and Nanotechnology, SRM Institute of Science and Technology, Kattankulathur, Tamil Nadu, 603 203, India.

[b] Department of Energy Science and Technology, Environmental Waste Recycle Institute, Myongji University, Yongin, Gyeonggi-do 17058, Republic of Korea.

*Corresponding Author E-mail: kathirvv@srmist.edu.in

## Abstract

Developing materials that intrinsically combine low thermal conductivity with favourable electron transport remains a central challenge in thermoelectric power generation. The present study systematically evaluates the stability, bonding nature, and thermoelectric properties of the mixed-anion chalcohalide $CuBiSeI_2$ via density functional theory-based electronic structure calculations coupled with semi-classical Boltzmann transport analysis. Phonon dispersion, elastic constant and formation-energy evaluations confirm its structural, mechanical and thermodynamic stability. Weak Cu-I interactions and pronounced lattice anharmonicity strongly inhibit phonon heat transport, yielding an ultralow average lattice thermal conductivity of 0.16 W $m^{-1}$ $K^{-1}$. Owing to their longer relaxation time and band convergence, p-type $CuBiSeI_2$ exhibits superior electron transport performance, reaching a $zT$ peak value of 1.46 at 300 K and 3.49 at 600 K along the c-axis. Our results demonstrate that coupling soft chemical bonding with band-degeneracy engineering in anisotropic layered structure provides an effective design route towards next-generation thermoelectric devices.

# Graphical Abstract

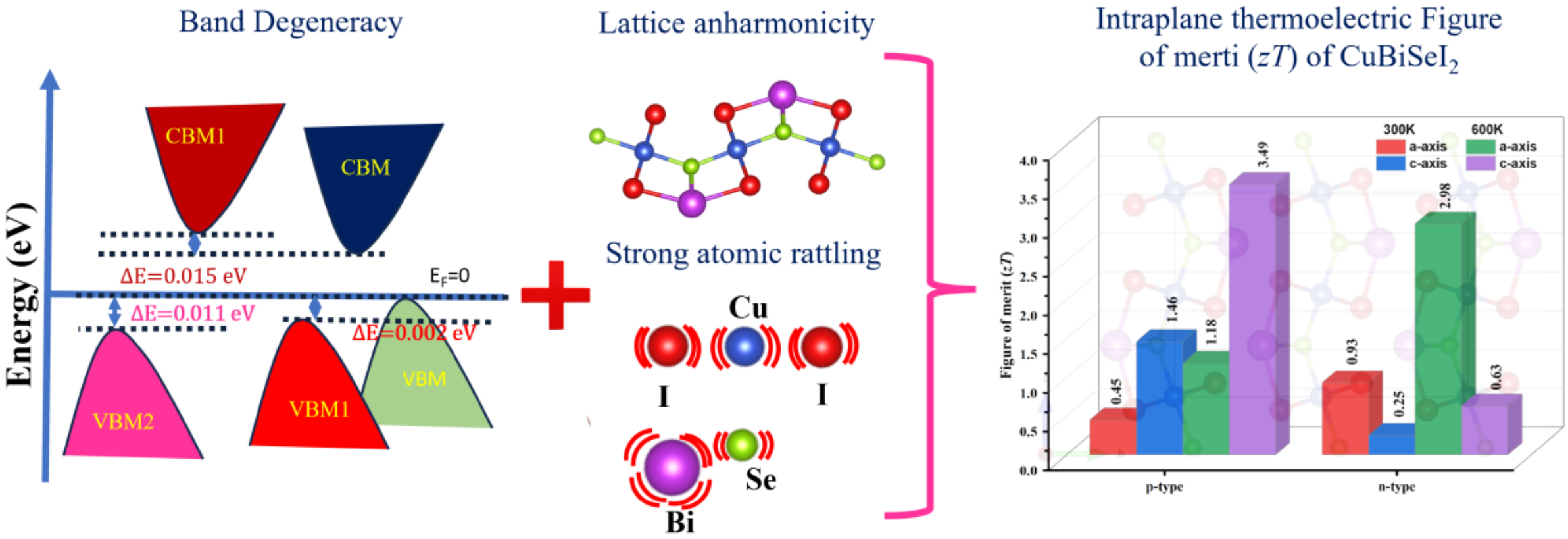

# 1. Introduction

Recent advancements in cutting-edge technologies, such as the Internet of Things and flexible electronics, have enhanced the real-time interconnectivity among human users, physical objects, and the surrounding environment. This interconnectivity is offered in various sectors, including healthcare, artificial intelligence, security, and general information technology. However, most existing flexible electronic devices depend on conventional batteries. Due to capacity limits and short lifespans, it demands frequent recharging and replacements. To overcome these limitations, the development of self-sustaining, and continuous energy harvesting technology with low maintenance is critical. Within this domain, flexible Thermoelectric (TE) materials play an important role in developing self-reliant and sustainable devices.[1–3] Basically, the Seebeck, Peltier, and Thomson effects determine the direct conversion of heat into electrical energy in TE materials.[4] Thermoelectric devices are constructed from TE materials which generates electricity by capturing waste heat under an applied temperature gradient,[5,6] while also enabling all-solid-state cooling driven by an electric current.[7,8] These devices provide remarkable advantages like: high durability, compact dimensions, noiseless operation with, no moving parts.[9]

The dimensionless figure of merit, $zT = S^2\sigma/(\kappa_e + \kappa_L)\,\mathrm{T}$ is widely used to quantify the TE performance of materials, which significantly influences the efficiency of TE devices. which incorporates the Seebeck coefficient ($S$), electrical conductivity ($\sigma$), electronic thermal conductivity ($\kappa_e$), lattice thermal conductivity ($\kappa_L$), and absolute temperature ($T$). A Favorable TE material demands high power factor ($PF = S^2\sigma$), while maintaining low thermal conductivity (i.e., $\kappa_e + \kappa_L$).[10–12] Over the past two decades, researchers focus to find TE materials with $zT > 1$. One of the major problems achieving high power factor is the inherent trade-off between $\sigma$ and $\kappa_e$. Fine-tuning both parameter varies with the carrier concentration and the properties of band structure.[13–16] The lattice thermal conductivity ($\kappa_L$) is determined by the volumetric specific heat ($C_v$), phonon group velocity ($v_g$), and the phonon relaxation time as described by kinetic theory.[17] It follows that suppressing $\kappa_L$ can be achieved through the three fundamental strategies: (i) shorter relaxation time can be achieved through defect engineering involving point defects, dislocations, and structural interfaces such as intergranular interfaces, nanoscale twin boundaries, and stacking sequence defects. [18–24] ; (ii) reduced lattice softening or heavy-atom substitution,[25] and (iii) lowered $C_v$ through superionic behaviour.[26]

Halides like AgCl, and CuCl have been significantly explored for ionic conduction and optoelectronic applications; its thermoelectric performance is characterized by intrinsically low $\kappa_L$ and *PF*.[27,28] Single-cation chalcohalides SbSI and BiSI exhibit a low $\kappa_L$ and moderate electronic properties.[29] These compounds have stereochemical active lone pairs and weak bonding to exhibit strong anharmonicity and suppress lattice thermal conductivity along a- and b-axis (0.18-0.43 W $m^{-1}K^{-1}$ ). Furthermore, double cation chalcohalides, such as $CuBiSeCl_2$, $CuBiSeBr_2$, and $CuBiSCl_2$, exhibit low lattice thermal conductivities of 0.24 W $m^{-1}K^{-1}$, 0.65 W $m^{-1}K^{-1}$, and 0.40 W $m^{-1}K^{-1}$, respectively.[30,31] The intrinsic low lattice thermal conductivity of these materials has been attributed to strong anharmonicity, low group velocity, and anisotropic chemical bonding. Despite the growing interest in these layered compounds, the effect of iodine substitution at the halogen site remains unexplored. Addressing this knowledge gap is essential to elucidate the role of halogen mass in governing both structural integrity and fundamental phonon behaviour.

With this motivation, we employed first-principles calculations to systematically investigate the direction-dependent lattice thermal conductivity and electron transport properties of $CuBiSeI_2$ chalcohalide. Our analysis reveals that the structure is thermal and mechanically stable. We observe that the layered structure exhibits lower group velocity and higher Grüneisen parameter facilitating ultra-low lattice thermal conductivity $\kappa_L$ value of 0.16 W $m^{-1}$ $K^{-1}$ at room temperature. Simultaneously, the band degeneracy enhanced the carrier mobility and led to the higher electrical conductivity along a specific direction. This favourable electron and phonon transport properties resulted in improved TE performance.

## 2. Computational Methods

The Vienna *ab initio* Simulation Package (VASP)[32,33] was employed to optimize the $CuBiSeI_2$ crystal structure, while core-valence electron interactions were treated using the projected-augmented-wave (PAW) method. The valence configuration explicitly includes valence states for Cu ($3d^{10}\,4s^1$), Bi ($5d^{10}\,6s^2\,6p^3$), Se ($4s^2\,4p^4$), and I ($5s^2\,5p^5$), while the Perdew-Burke-Ernzerhof (PBE) functional was employed to account for exchange-correlation effects.[33] Lattice parameters and atomic coordinates were fully relaxed using a plane wave kinetic energy cut-off of 400 eV and a 6x2x3 Monkhorst-Pack *k*-mesh, achieving the convergence criteria of $10^{-8}$ eV for total energy and $10^{-7}$ eV/Å for Hellmann-Feynman force. The Heyd-Scuseria-Ernzerhof (HSE06) hybrid functional, incorporating spin-orbit coupling (SOC) was employed to address the band gap underestimation associated with PBE functional. Furthermore, the strength of bonding and antibonding interactions was quantitatively assessed using crystal orbital Hamilton population (COHP) analysis.[34] This calculation is performed using LOBSTER, based on the self-consistent electronic structure obtained from VASP optimization, whereas the mechanical properties are calculated using the *ElaStic* code.[35]

The finite displacement method, implemented in the phonopy package were employed to calculate the phonon dispersion spectra.[36] To examine the dynamical properties, a 3x1x2 supercell with 20 atoms is used and displaced supercells were created using the finite-displacement methods. For each displaced structure, the atomic forces were calculated through a single-point calculation using a 3x3x3 *k*-mesh. All the forces are collected in the form of a dynamical matrix. It was employed to determine the phonon dispersion spectra, group velocity and Grüneisen parameters. Furthermore, the lattice thermal conductivity ($\kappa_L$) was evaluated using the modified Debye (mDC) model, Slack model, and iterative solution of phonon Boltzmann transport equation (PBTE-Iterative). The mDC and PBTE-Iterative models were executed with the AICON2 and ShengBTE programmes.[37,38] The Slack model is manually implemented using elastic constants to estimate the temperature-dependent $\kappa_L$. The third-order interatomic force constants (IFCs) were calculated using the *third-order.py* python script. The convergence of these IFCs was examined by varying the number of nearest neighbours, achieving convergence at a cutoff distance of 0.45 nm. Furthermore, a converged 7x7x7 *q*-mesh and a scaleboard value of 0.5 nm were employed, with a convergence threshold of 0.05 $W\ m^{-1}\ K^{-1}$. (Refer **Figure S1a-c** of supporting information).

The electron transport properties were evaluated using AMSET code, which efficiently and reliably solves the Boltzmann transport equation (BTE).[39] It employs the momentum relaxation time approximation to solve the BTE, accounting for multiple scattering mechanisms, such as acoustic deformation potential ($\tau_{aco}$), impurity ($\tau_{imp}$), and polar optical phonon ($\tau_{pop}$) scattering mechanisms. The scattering rates, the band structure, deformation potential, dielectric constant, and elastic constants are calculated using VASP to evaluate the scattering rates. Furthermore, the total relaxation time ($\tau_{total}$) is calculated by the Matthiessen’s rule i.e. $\tau_{total} = 1/\tau_{aco} + 1/\tau_{imp} + 1/\tau_{pop}$. Based on the convergence analysis, an interpolation factor of 12 was employed, as shown in **Figure S1 (d).**

# 3. Results and Discussions

## 3.1. Crystal structure and Chemical Bonding analysis

The orthorhombic crystal structure of the double cation chalcohalide $CuBiSeI_2$ (*Cmcm* space group), visualized using VESTA, is illustrated in **Figure 1 (a)**. The structural optimization yielded lattice parameters $a = 4.18$ Å, $b = 13.70$ Å, and $c = 9.56$ Å. This value is compared with the earlier reports on multi-anion chalcohalides (refer **Table S1**). The unit cell constitutes two distinct coordination environments in terms of Cu-centered octahedra and Bi-centered polyhedrons. These $CuSe_2I_4$ octahedra shares their Se apexes along their edges with $BiSe_2I_6$ polyhedrons. As a consequence of Bi $6s^2$ lone pair electrons, this polyhedron transforms to $BiSe_2I_2$ trigonal bipyramid. Although the ionic radii of $I^-$ and $Se^{2-}$ are similar, the Cu-I bonds (2.88 Å) in the basal plane of the octahedra are longer than the Cu-Se apex bonds (2.53 Å). The Cu-I bond length is greater than the combined ionic radii of $Cu^+$ and $I^-$ ions. This indicates the weaker bonding nature of Cu-I. In $BiSe_2I_2$ trigonal bipyramid, Bi-Se bonds (2.82 Å) are shorter than the Bi-I bonds (3.12 Å). To further understand the chemical bonding character of this system, 2D electron localization function is mapped in **Figure 1 (b)**. Here, blue, red, and green colours represent ELF = 0 (no bonding), ELF = 1 (complete localization), and ELF = 0.5 (equally distributed electrons), respectively. This ELF clearly picturizes the weaker bonding between Cu-I, while Bi-Se has relatively stronger covalent bonds. It is also interesting to note the mushroom shaped ELF around Bi atom, indicating the stereochemical activity of Bi $6s^2$ lone pair electrons. This clearly captures the presence of $[Cu_2Bi_2Se_2I_4]$ flexible bilayers along *b*-axis. Within this bilayer, there is an assembly of $[BiSeI_2L]$ chains and corner shared $[BiSe_2I_2]$ trigonal bipyramids along *a*-axis, which is interconnected to Se-Cu-Se linear bonds. Here, L represents the lone pair electrons.[40]

To analyse the pairwise atomic interactions in $CuBiSeI_2$, the COHP analysis is performed (See **Figure 1 (c)**). This approach paves the way for quantitative determination of bonding strength in bonding, antibonding and nonbonding states. A clear antibonding state of Cu-I bond is observed below the Fermi energy. In addition, Bi-Se bond exhibit strong bonding states. The -ICOHP values listed in the inset also validates the observed bonding strength of selected bonds. Larger magnitudes of negative ICOHP values indicate stronger chemical bonding, while smaller magnitudes indicate weak interaction. Thus, Cu-I cation-anion pair exhibits relatively weaker bonding in the studied chalcohalide. This weak co-ordination softens the lattice via destructive interference of quantum mechanical wavefunctions between orbitals of different pairs. This phenomenon promotes phonon scattering process and thus acts as a signature of low lattice thermal conductivity in $CuBiSeI_2$. This weak Cu-I cation-anion bonding also suggests treating the $CuSe_2I_4$ octahedra as a linear Se-Cu-Se bond. The moderate ICOHP value between Cu-Se indicates their non-negligible interaction.

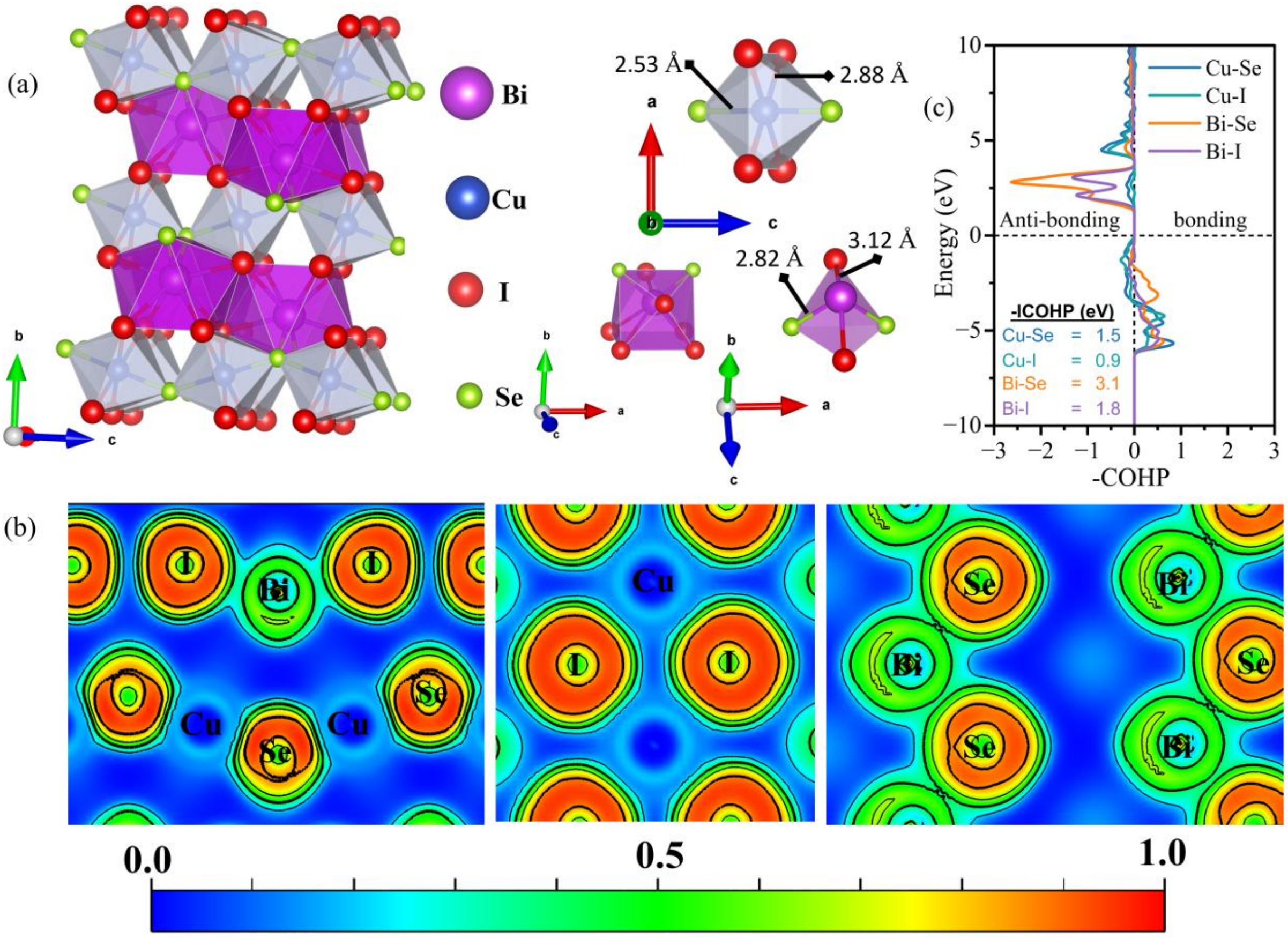

**Figure 1. (a)** Crystal structure of $CuBiSeI_2$ with local atomic configurations, **(b)** 2D Electron Localization Function map, and **(c)** COHP-based bonding analysis of $CuBiSeI_2$

### 3.2. Stability analysis

The formation and cohesive energies were evaluate using the following equation (1) and (2), to examine the feasibility of experimental synthesis.[41,42]

$$E_{\text{Form}} = \frac{E(\text{CuBiSeI}_2)-E(\text{Cu}_{\text{solid}})-E(\text{Bi}_{\text{solid}})-E(\text{Se}_{\text{solid}})-E(\text{I}_{2(\text{solid})})}{5}\ \text{eV/atom} \qquad (1)$$

$$E_{\text{coh}} = \frac{(E(\text{Cu}_{\text{atom}})+E(\text{Bi}_{\text{atom}})+E(\text{Se}_{\text{atom}})+2E(\text{I}_{\text{atom}}))-E(\text{CuBiSeI}_2)}{5}\ \text{eV/atom} \qquad (2)$$

Here, $E(\text{CuBiSeI}_2)$ represents the ground-state energy of the compound (in eV/f.u.), $E((\text{Cu/Bi/Se/I})_{\text{solid}})$ denoted the energy of corresponding elements in their ground state structure (in eV/f.u.) and $E((\text{Cu/Bi/Se/I})_{\text{atom}})$ the energy of the individual atoms (in eV/atom) respectively. $CuBiSeI_2$ exhibits a negative formation energy of -0.25 eV/atom, indicating energetic favourability and potential experimental synthesizability. Furthermore, the energy required to completely separate a compound into its constituent atoms is quantified by its cohesive energy. The calculated value of 3.26 eV/atom for $CuBiSeI_2$, indicating strong interatomic bonding and suggesting structural stability. The thermal stability of $CuBiSeI_2$ is studied by performing AIMD simulations upto 7 ps (Refer **Figure 2 (a)**). It is apparent that the energy and temperature fluctuations are negligible both at 300 and 600 K. The crystal structures after simulations are shown in **Figure 2 (b)**. The atomic displacements are small with slight increase in higher temperature. Despite these displacements, the structure remains undeformed, without any bond cleavage. These results indicate the structural stability of $CuBiSeI_2$ upto 600 K.

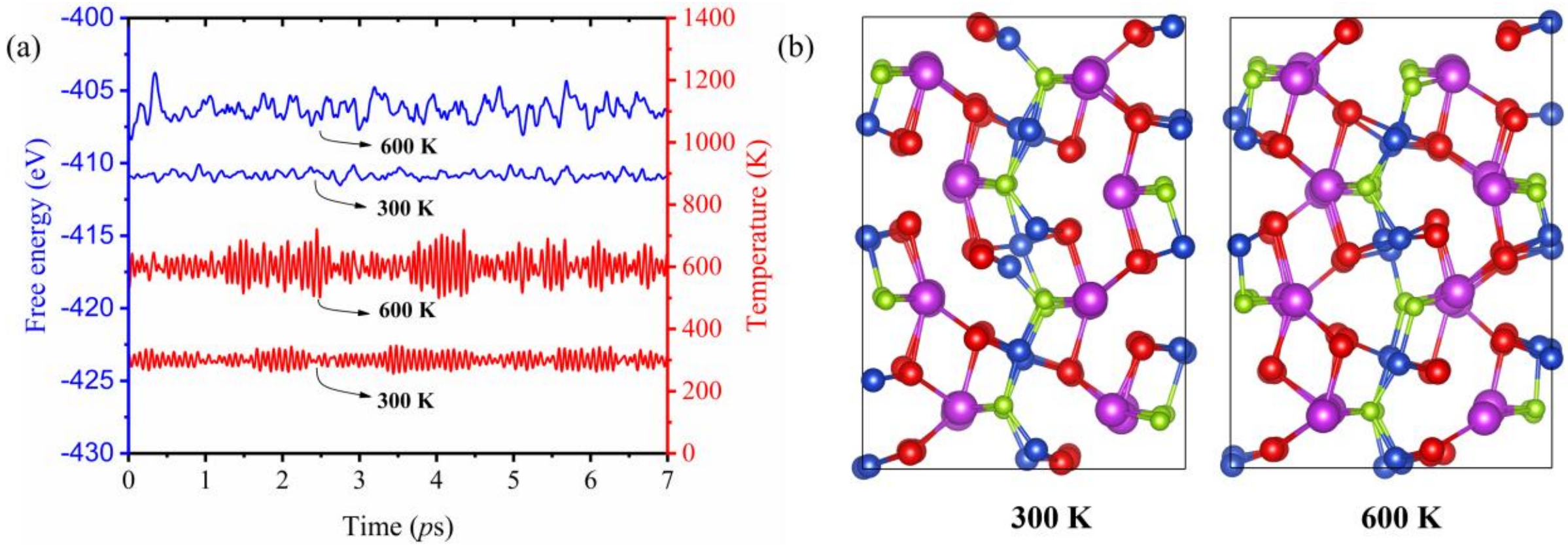

**Figure 2. (a)** Evaluation of Free energy and temperature and **(b)** The final structure at 300 and 600 K

The mechanical stability of $CuBiSeI_2$ compound is necessary practical device application. Therefore, the elastic constants were determined using the *ElaStic* code.[35] The orthorhombic structure is characterized by *nine* independent elastic constants, as listed in **Table 1**. The mechanical stability of the compound is further evaluated Born’s stability criteria.[43] The essential and suitable condition for the mechanically stable orthorhombic system is given in **equation 3**. As $CuBiSeI_2$ fulfils these criteria, it can be recognized as stable compound. Using Voigt-Reuss-Hill approximation, Bulk modulus ($B$), Young’s modulus (Y), and shear modulus ($G$), were calculated according to **equation 4**.[44–46]

$$C_{11} > 0;\ C_{11}C_{22} > {C_{12}}^2;\ C_{44} > 0;\ C_{55} > 0;\ C_{66} > 0;\ C_{11}C_{22}C_{33} + 2C_{12}C_{13}C_{23} - C_{11}{C_{12}}^2 - C_{22}{C_{13}}^2 - C_{33}{C_{12}}^2 > 0 \tag{3}$$

$$B = \frac{B_V + B_R}{2}\ ;\ G = \frac{G_V + G_R}{2};\ Y = \frac{9BG}{3B + G} \tag{4}$$

$$\nu = \frac{3B - 2G}{2(3B + G)} \tag{5}$$

The significant Bulk (62.93 GPa) and shear modulus (24.89 GPa) indicate its considerable resistance to dimensional changes and plastic deformation. The Young’s modulus of 65.97 GPa reflects the rigidity of the compound. Pugh’s ratio (B/G) is used to assess the ductility of a material. Pugh’s criterion indicates that a material with a B/G ratio beyond 1.75 is ductile. While, materials with B/G ratio below 1.75 are known for their brittle nature.[47] The B/G ratio of $CuBiSeI_2$ (2.53) significantly exceeds the threshold, indicating its ductility. The bonding characteristics of the compound are evaluated using Poisson's ratio ($\nu$), obtained from **Equation 5.** Covalent, ionic-covalent, and ionic bonding are associated with $\nu$ values below 0.15, within 0.2-0.3, and within 0.3-0.5, respectively. In this instance, the value of $\nu$ for the studied system is 0.32, signifying its ionic bonding characteristics.

**Table 1:** Elastic constants of $CuBiSeI_2$ is listed in the units of GPa.

| $C_{11}$ | $C_{12}$ | $C_{13}$ | $C_{22}$ | $C_{23}$ | $C_{33}$ | $C_{44}$ | $C_{55}$ | $C_{66}$ |
| --- | --- | --- | --- | --- | --- | --- | --- | --- |
| 71.52 | 43.5 | 56.75 | 122.18 | 33.22 | 116.9 | 19.17 | 18.76 | 41.93 |

## 3.3. Phonon transport properties

### 3.3.1. Phonon dispersion

The calculated phonon dispersion spectrum of $CuBiSeI_2$ is shown in **Figure 3 (a)**. Adhering to the orthorhombic symmetry, 60 branches are observed, consisting of 3 acoustic and 57 optical branches. The absence of negative frequencies across the entire Brillouin zone indicates that the system is dynamically stable. The overall highest frequency is 5.54 THz, with the acoustic mode maximum frequency around 0.88 THz. Fundamentally, acoustic modes contribute more heat conduction.[48] Notably, the acoustic and optical modes exhibit strong coupling. This phenomenon can facilitate optical-acoustic phonon scattering process, resulting decreased lattice thermal conductivity. In contrast, the optical-optical phonon band gap observed from 3.94 to 4.26 THz leads to an increase $\kappa_L$. Over the entire spectrum, this band gap is located within the high frequency regime. Hence, it is expected to have less influence on phonon propagation.

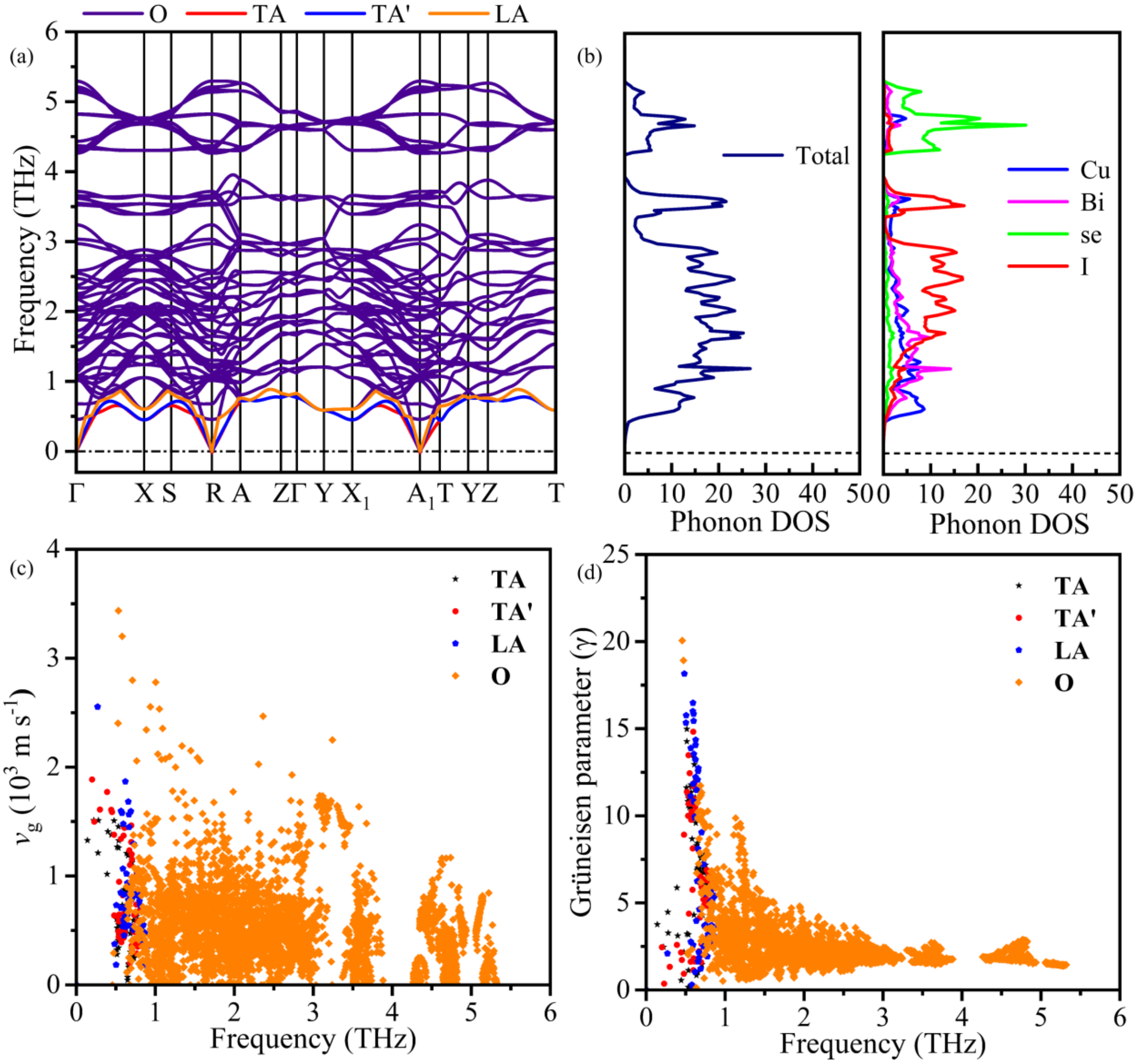

**Figure 3.** **(a)** Phonon dispersion along high-symmetry paths, **(b)** Total density of states and individual atomic contribution, **(c)** group velocity, and **(d)** Grüneisen parameter of the phonon branches

The total phonon density of states and its corresponding atom contributions is illustrated in **Figure 3 (b)**. The acoustic branches are significantly contributed by Cu atoms, while the lower-frequency optical branches involve vibrations of both Bi and Cu atoms. This signifies the predominant role of cations in determining the phonon propagation characteristics. The optical phonon modes in the intermediate- and high-frequency regions mainly arise from the vibrations of I and Se atoms. Hence, these two anions are expected to have less influence on phonon scattering while playing critical role in maintaining structural dimensionality.

### 3.3.2. Group velocity and Grüneisen parameter

Phonon group velocity ($v_g$) and Grüneisen parameter were analysed to gain insight into the lattice thermal conductivity of $CuBiSeI_2$. The phonon group velocity characterizes the speed at which vibrational energy propagates through the crystal. Mathematically, it is expressed as follows: $v_i(q) = \frac{\partial \omega_i(q)}{\partial q}$.[49] **Figure 3 (c)** presents the frequency dependence**,** clearly indicating the acoustic and low-frequency optical branches play a major role in phonon transport. Among the acoustic branches, LA exhibits higher $v_g$, indicating its higher longitudinal elastic restoring forces. Each acoustic branch can be derived from the mathematical average of $v_g$ at $\Gamma$ points. The calculated average $v_g$ of individual acoustic modes TA, TA$'$, and LA are 1075 m $s^{-1}$, 1155 m $s^{-1}$, and 1387 m $s^{-1}$, respectively. The overall average group velocity of the acoustic branches derived from ${v_g}^2 = \frac{1}{3}({v_{TA}}^2 + {v_{TA'}}^2 + {v_{LA}}^2)$ is 1205 m $s^{-1}$.[50] This moderate $v_g$ is expected to shorten the phonon relaxation time. On the other hand, Grüneisen parameter ($\gamma$), a quantitative indicator of lattice anharmonicity, is depicted in **Figure 3 (d).** The acoustic phonon frequency and lower frequency optical branches possess larger anharmonicity ($\gamma$ up to 20), while most of the mid and high frequency optical modes has $\gamma$ less than 5. The $\gamma$ of TA, TA$'$, and LA are 7.4, 6.4, and 7.1, resulting average of 7.0. This moderate $v_g$ and higher $\gamma$, which mainly arises from Bi and Cu atomic vibrations, reflecting high lattice anharmonicity and low thermal conductivity in $CuBiSeI_2$ system.

### 3.3.3. Lattice thermal conductivity

To assess the thermoelectric properties of $CuBiSeI_2$, the lattice thermal conductivity ($\kappa_L$) was determined by different approaches, including the PBTE-Iterative model via ShengBTE, as well as the Slack model (manual) and modified Debye-Callaway model via AICON2 as shown in **Figure 4 (a)**. Among the available approaches, ShengBTE is particularly advantageous due to its iterative approach to solving the full linearized phonon BTE, which surpasses the limitations of the relaxation-time approximation. This enables a more accurate treatment of anharmonic three-phonon scattering processes and lattice heat transport, especially in strongly anharmonic materials. At room temperature, $CuBiSeI_2$ has an ultra-low $\kappa_L$ of 0.16 W $m^{-1}K^{-1}$ that closely approaches BiSI (0.2 W $m^{-1}K^{-1}$), $CuBiSeCl_2$ (0.24 W $m^{-1}K^{-1}$), and $CuBiSeBr_2$ (0.65 W $m^{-1}K^{-1}$) at 300 K, as well as the perovskite $CsPbI_3$ (0.15 W $m^{-1}K^{-1}$) at 550 K.[29,30,51] This ultra-low $\kappa_L$ is due to the incorporation of heavy iodine (*I*) atoms into the crystal lattice. The heavier *I* atom leads to lattice anharmonicity and a notable reduction in interatomic bonding strengths, as indicated by reduced -ICOHP values. This collective lattice dynamics reduces phonon relaxation time and group velocities, leading the system towards a glass-like thermal conductivity suitable for high-efficiency thermoelectric conversion. The direction dependent lattice thermal conductivity calculated using ShengBTE with respect to temperature for $CuBiSeI_2$ is illustrated in **Figure 4 (b)**. Quantitatively, at 300 K, $\kappa_L$ along the *a*-, *b*-, and *c*-axis is 0.13, 0.10, and 0.26 W $m^{-1}K^{-1}$ respectively. The $\kappa_L$ value along the *b*-axis is lower than that along the *a*-axis and *c*-axis and decreases rapidly with increasing temperature, indicating the role of strong phonon scattering.

To reveal the fundamental source of the anisotropic lattice thermal conductivity ($\kappa_L$) in $CuBiSeI_2$, we investigated the directional characteristics of Cu atomic displacements and phonon transport pathways as shown in **Figure 4 (c)**. The potential energy surface along the *a*-axis is nearly flat, indicating large Cu displacements and strong anharmonicity. Comparatively, moderate Cu displacements are observed along the *b*-axis, whereas the *c*-axis exhibits minimal displacement. These pronounced anharmonic Cu vibrations along the *a*- and *b*-axis directions significantly enhance phonon scattering, thereby suppressing heat transport and reducing $\kappa_L$. In contrast, the restricted Cu displacement along the *c*-axis has weak phonon scattering, enabling more effective phonon propagation and consequently higher thermal conductivity along this direction. Along the *c*-axis, the crystal structure analysis reveals that the presence of weak Cu-I bonds, the octahedra can be treated as a simple linear Se-Cu-Se chain. These connected Cu-Se chains with bond strength of -1.53 eV provide continuous heat conduction channels, which gives a moderate $\kappa_L$. Despite the higher Cu displacement along *a*-axis, $\kappa_L$ is lower along *b*-axis. This observation can be understood from the crystallographic limitations of the layered $CuBiSeI_2$ system. The *a*-axis is dominated by Bi-Se (-ICOHP = 3.07 eV) and Cu-I (-ICOHP = 0.84 eV) bonds. Although weak Cu-I bonds promote scattering process, the strong Bi-Se bonds facilitate phonon propagation. The weak interlayer van der Waals forces along the *b*-axis, coupled with the moderate Cu displacement observed from PES, strongly impedes phonon propagation and results ultralow $\kappa_L$ along *b*-axis. The average $\kappa_L$ of $CuBiSeI_2$ at room temperature is compared against well-established ultra-low lattice thermal conductivity frameworks and related other families of materials in **Figure S2**. The suppressed $\kappa_L$ relative to most promising analogues points to strong anharmonicity driven by the combined influence of weak Cu-I interactions and stereochemical active Bi lone pairs.

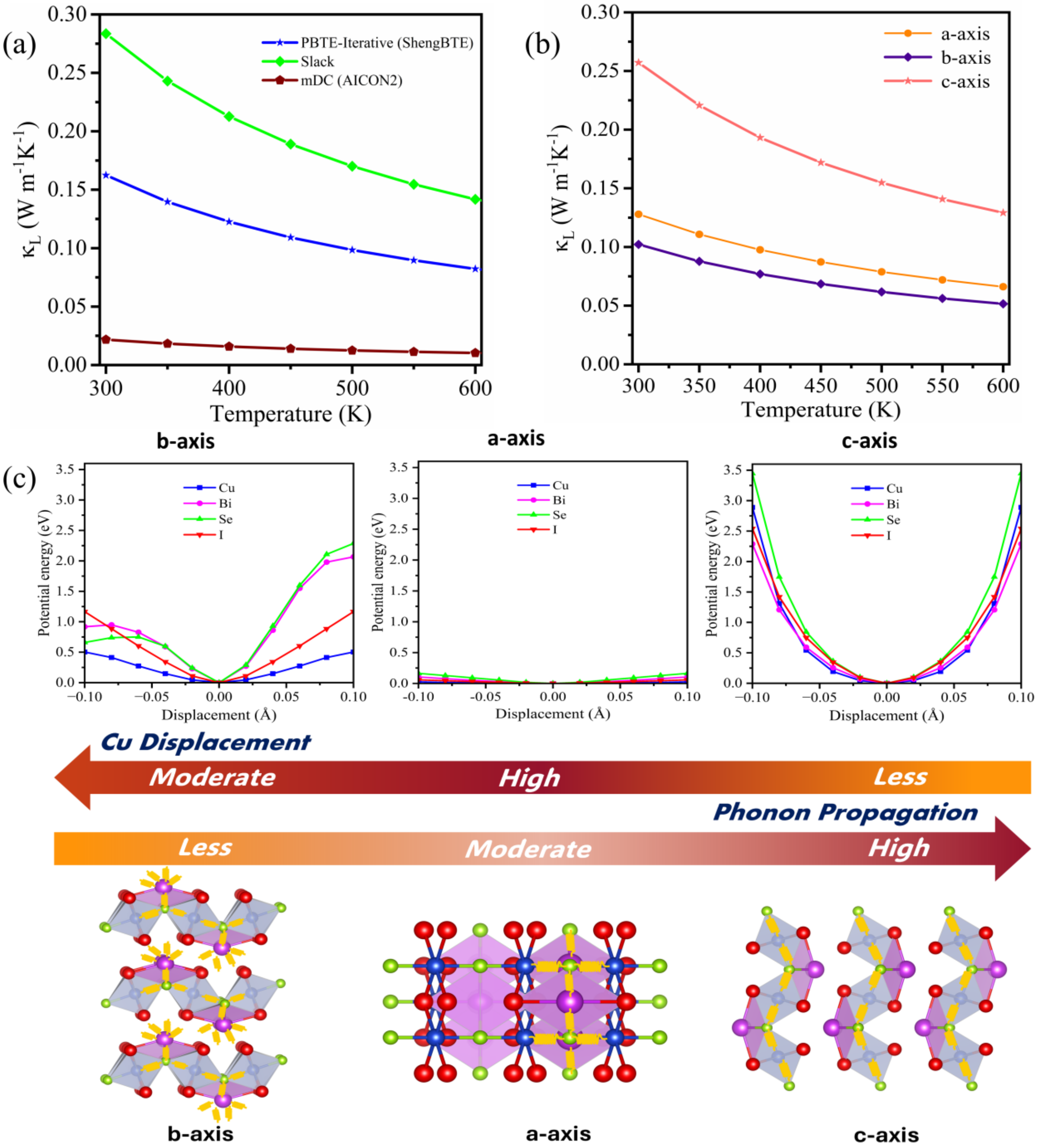

**Figure 4**. **(a)** Lattice thermal conductivity calculated using various methods, **(b)** Direction-dependent lattice thermal conductivity, and **(c)** Potential energy surface and structural pathways for phonon propagation along *a*-, *b*-, and *c*-axis

## 3.4. Electronic structure

The electronic band structure and density of states (DOS) provide a deep insight into the electron transport properties of $CuBiSeI_2$, as shown in **Figure 5 (a, b)**. The high-symmetry *k*-path for post-perovskite structure is $\Gamma - X - S - R - A - Z - \Gamma - Y - X1 - A1 - T - Y - Z - T$**.**[52] Here, an indirect band gap of 1.18 eV is observed, with the valence band maximum (VBM) along Γ-Y and conduction band minimum (CBM) at the Γ point. This value is lower than most of the double cation chalcohalides, as listed in **Table S1**. Investigation of the total and partial electronic density of states signifies that the VBM and CBM are primarily contributed by *I (p)* and *Bi (p)* atoms. In addition, 2-fold degenerate bands are observed at Γ (VBM1) and Γ-X (VBM2) with energy differences of 0.002 and 0.011 eV from the VBM. At the same time, conduction band has *one* degenerate band at *S* (CBM1) with the energy difference of 0.015 eV. This band convergence has complementing effect on electrical conductivity. With slight thermal agitation, the carriers in the degenerate band take part in conduction. Thus, holes are expected to have higher $\sigma$ than electrons. To understand the trends in transport properties, a quantitative calculation of the effective mass ($m^*$) is essential. Hence, the effective mass of charge carriers is evaluated along different directions based on the AMSET and listed in **Table S2**. The $m_e^*$ along Γ–X, Γ–Y and Γ–Z is $0.73\,m_0$, $0.67\,m_0$, and $1.28\,m_0$, respectively. Similarly, $m_h^*$ along Γ–X, Γ–Y and Γ–Z is $1.87\,m_0$, $1.20\,m_0$, and $0.41\,m_0$. Interestingly, along *a*- and *b*- axis $m_e^*$ is lighter than $m_h^*$, while along *c*-axis, effective mass of electrons is heavier.

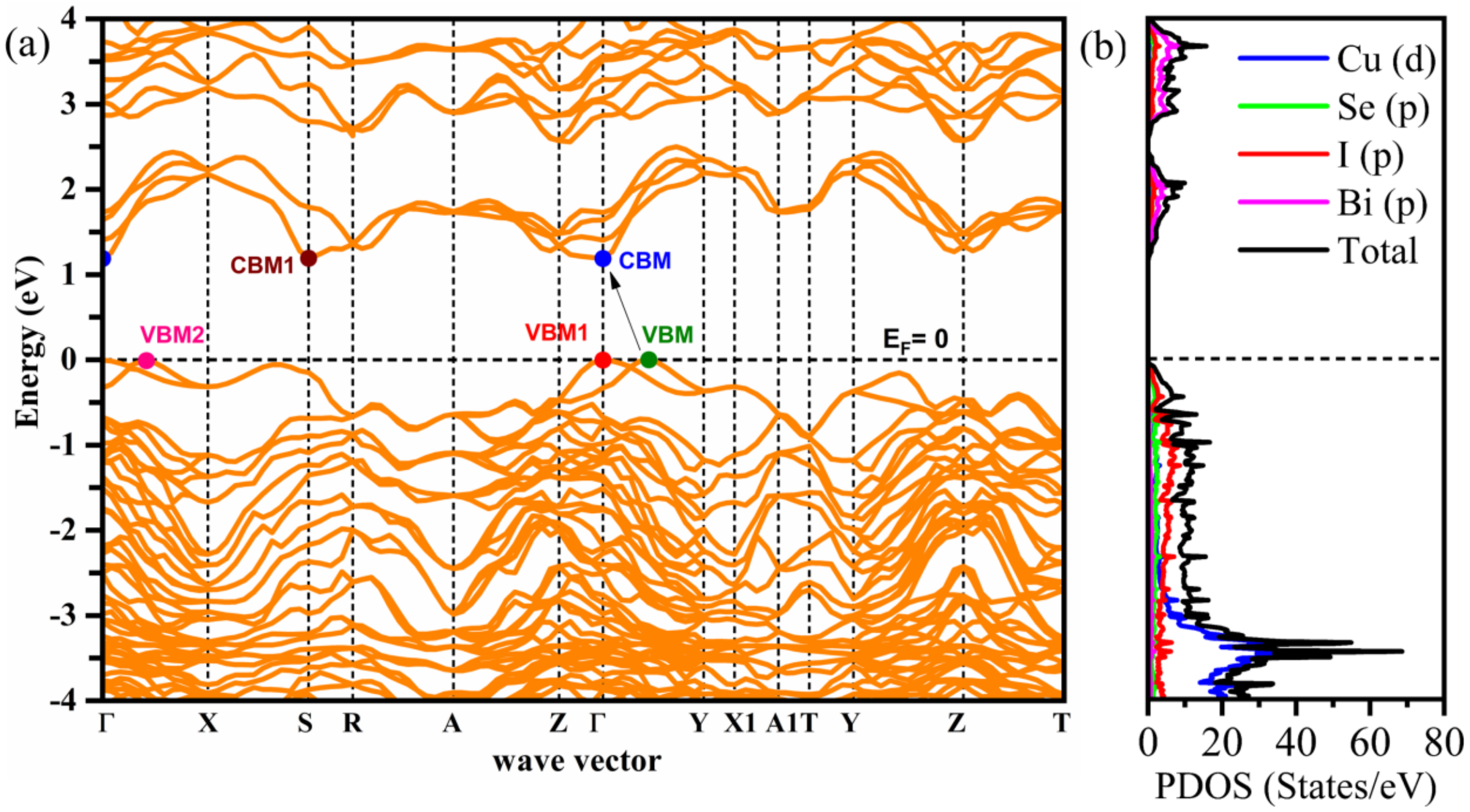

**Figure 5. (a)** Electronic band structure along high-symmetric points, and **(b)** Atom and Orbital projected density of states of $CuBiSeI_2$.

## 3.5. Electron transport properties

### 3.5.1. Relaxation time and Electrical conductivity

Usually, the constant relaxation-time approximation (CRTA) overestimates the electron transport properties. To overcome this limitation, the relaxation time is evaluated through AMSET package which includes various scattering mechanism. **Figure S3** display the contribution of different mechanism to relaxation time as a function of carrier concentration at 300 and 600 K for both holes and electrons. POP scattering is originated from the vibration of optical phonon modes creating dipoles which gets scattered. Basically, the displacement of atoms from their atomic position modifies the electronic structure and thus facilitates in coupling of conduction band edge electrons and phonon. This electron and acoustic phonon interaction gives rise to ACO scattering mechanism. The impurity scattering is governed mainly by the charged defects in the lattice.[53]

In $CuBiSeI_2$, the magnitude of $\tau_{pop}$ and $\tau_{aco}$ is constant with $n$, while $\tau_{imp}$ decreases significantly. That is, at high concentration region, there will be more free carriers leading to frequent impurity carrier scattering and thus strong decrease in $\tau_{imp}$ is observed. Irrespective of the carrier types, $\tau_{pop}$ and $\tau_{aco}$ decreases with temperature, attributed to the increased phonon population at high $T$. In contrast to these phonon-mediated process, in n-type $CuBiSeI_2$, $\tau_{imp}$ slightly increases at 600 K. The thermally agitated carriers possess higher kinetic energy and velocity facilitating them to pass through the ionized impurity faster. Therefore, impurity scattering rate decreases, leading to increased relaxation time and mobility. However, in high carrier concentration regime, due to the presence of more impurities $\tau_{imp}$ becomes almost temperature independent.[54] In p-type $CuBiSeI_2$, both at low and high carrier concentration regime, $\tau_{imp}$ varies with temperature. The strong scattering of holes, even at low carrier concentrations, is correlated with the existence of two-fold degenerate bands near the VBM, which generates more holes at high $T$. The $\tau_{tot}$ obtained by Matthiessen’s rule for holes and electrons at 300 K (600 K) for carrier concentration $1 \times 10^{19}$ $cm^{-3}$ is 0.3 fs (0.14 fs) and 9.5 fs (4.2 fs). Also, the phonon mediated POP scattering mechanism is observed to be the decisive factor in dictating the mobility of both the carriers in $CuBiSeI_2$**.** This indicates that charge carriers are predominantly scattered by out-of-plane atomic vibrations.

**Figure 6 (a, b)** presents the anisotropic carrier mobility as a function of temperature along the *a*-, *b*-, and *c*-axis at a constant carrier concentration of $1 \times 10^{19}$ $cm^{-3}$. Both hole and electron mobilities are strongly anisotropic and decrease with increasing temperature. This indicates that dominant phonon scattering occurs at elevated temperatures. At 300 K, the hole mobility is higher along the *c*-axis (33.38 $cm^2/Vs$) than along the *a*-axis (4.30 $cm^2/Vs$) and substantially lower along *b*-axis (0.0055 $cm^2/Vs$). As the temperature increases to 600K, increasing carrier scattering reduces the hole mobility to 15.95 $cm^2/Vs$, 1.71 $cm^2/Vs$ and 0.0011 $cm^2/Vs$ along *c*-axis, *a*-axis, and *b*-axis, respectively. In contrast, at 300 K, electron mobility is higher along the *a*-axis (14.50 $cm^2/Vs$) than along the *c*-axis (7.28 $cm^2/Vs$) and lowest along *b*-axis (0.0063 $cm^2/Vs$). At 600 K, these values decrease to 7.15 $cm^2/Vs$, 2.45 $cm^2/Vs$, and 0.0016 $cm^2/Vs$ correspondingly. This contrasting trend between holes and electrons, especially along *c*-axis, can be attributed to the lighter effective mass of holes compared with that of electrons along a specific direction.

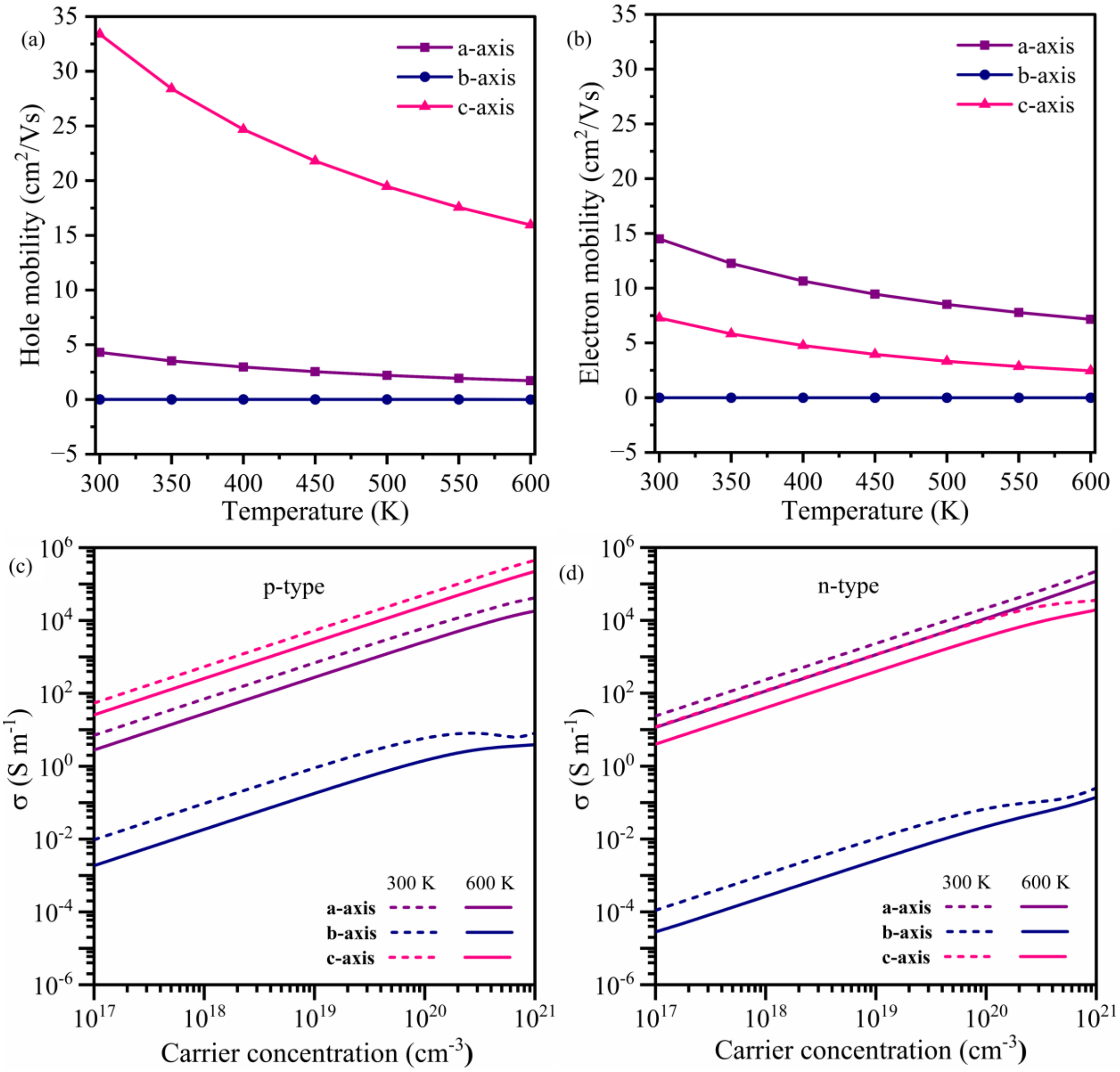

**Figure 6.** Anisotropic **(a)** hole and **(b)** electron mobility of $CuBiSeI_2$ as a function of temperature and carrier concentration dependent electrical conductivity for **(c)** p- and **(d)** n-type $CuBiSeI_2$ along *a*-, *b*- and *c*-axis.

The electrical conductivity ($\sigma$) is calculated from the calculated relaxation time ($\tau$) and $\sigma/\tau$, with the results shown in **Figure 6 (c, d)**. For both hole and electron doped $CuBiSeI_2$, the increase in electrical conductivity ($\sigma$) with carrier concentration is described by $\sigma = ne\mu$. were, $e$ denotes the charge and $\mu$ represents the carrier mobility. At a specific concentration of $1 \times 10^{19}$ $cm^{-3}$, $\sigma$ of p-type $CuBiSeI_2$ at 300 K (600K) along the *c*-axis is 5349 S $m^{-1}$ (2555 S $m^{-1}$), which is higher than that along *a*-axis 689 S $m^{-1}$ (274 S $m^{-1}$) and *b*-axis 0.89 S $m^{-1}$ (0.18S $m^{-1}$). For n-type material, at 300 K (600 K), $\sigma$ along *a*- axis is 2323 S $m^{-1}$ (1146 S $m^{-1}$), which is higher than the *c*-axis 1166 S $m^{-1}$ (394 S $m^{-1}$) and *b*-axis 0.0102 S $m^{-1}$ (0.0025 S $m^{-1)}$. This trend can be explained by considering the total relaxation time and carrier mobility. Overall, the electrical conductivity of p-type system is higher than the n-type system. This behaviour is associated with the presence of degenerate bands near the VBM, which exhibit lower effective mass, and higher mobility of holes.

### 3.5.2. Seebeck coefficient and Electronic thermal conductivity

**Figure7 (a, b)** illustrates the dependence of Seebeck coefficient on carrier concentration ($n$) for both p-type and n-type $CuBiSeI_2$ at 300 K and 600 K. It is observed that $S$ decreases with $n$ and increases with $T$, obeying Mott’s relation expressed as, $S = \frac{8\pi^2 k_B^2}{3eh^2} m_{DOS}^* T \left(\frac{\pi}{3n}\right)^{2/3}$. Here, $k_B$-Boltzmann constant, $h$-Planck’s constant, $e$-magnitude of the electron charge and $m_{DOS}^*$-density of states effective mass. At $n$ = $1x10^{19}$ $cm^{-3}$, the p-type Seebeck coefficient of $CuBiSeI_2$ at 300 K follows the order: *c*-axis (404 μV $K^{-1}$) > *a*-axis (386 μV $K^{-1}$) > *b*-axis (298 μV $K^{-1}$) whose magnitude increases to 473 μV $K^{-1}$,447 μV $K^{-1}$, and 364 μV $K^{-1}$, at 600 K. For n-type doping the order changes to *a*-axis (-366 μV $K^{-1}$) > *c*-axis (-342 μV $K^{-1}$) > *b*-axis (-288 μV $K^{-1}$). Along all the directions, higher $S$ values are observed for the p-type system compared with the n-type system. Following the inverse trend of $\sigma$, n-type system is expected to have higher $S$. The reason for this contradictory behaviour can be understood from the $m_{DOS}^*$ relation, $m_{DOS}^* = N_V^{2/3} m^*$. Although, the heavier effective mass of electrons favours higher $S$ in electron doped system, the presence of highly degenerate bands near VBM promotes higher DOS effective mass and thus Seebeck coefficient. At lower ($n = 1 \times 10^{17}$ $cm^{-3}$) and higher ($n = 1 \times 10^{20}$ $cm^{-3}$) carrier concentration regime, the existence of a clear cross-over indicates the bipolar conduction effect.

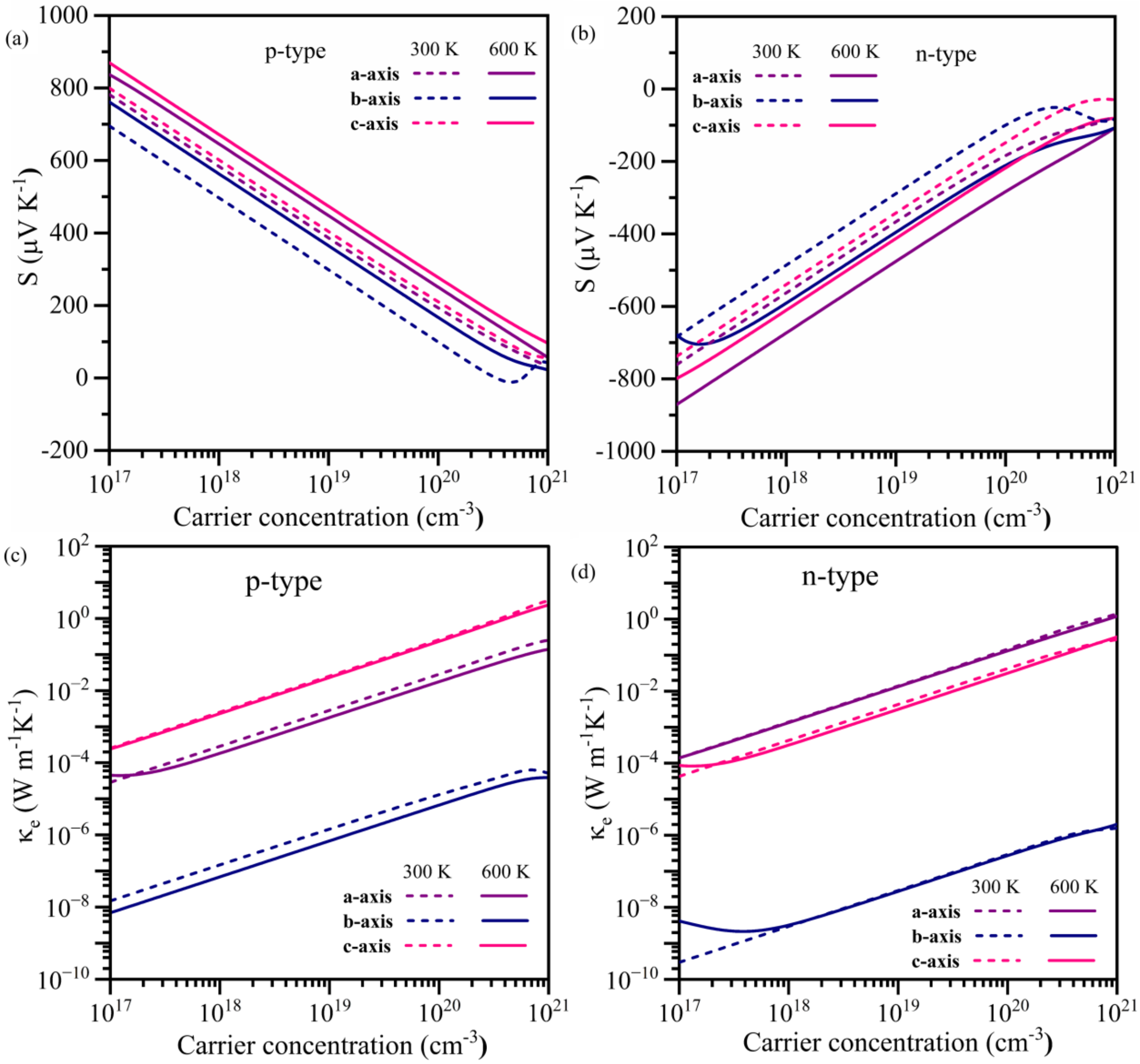

**Figure 7.** Carrier concentration dependence of **(a, b)** Seebeck coefficient and **(c, d)** Electronic thermal conductivity for p- and n-type $CuBiSeI_2$.

Additionally, the electronic thermal conductivity was evaluated from the relation, $\kappa_e = \kappa_0 - T\sigma S^2 = L\sigma T$. Here, $\kappa_0$ is the electronic thermal conductivity under closed circuit conditions, and $L$ is the Lorentz number.[55] **Figure 7 (c, d)** illustrates the calculated electronic thermal conductivity of $CuBiSeI_2$ for the p- and n-type. At $1 \times 10^{19}$ cm$^{-3}$, 300 K, the $\kappa_e$ of p-type $CuBiSeI_2$ shows anisotropic trend of *c*-axis (0.0252 W m$^{-1}$K$^{-1}$) > *a*-axis (0.0028 W m$^{-1}$K$^{-1}$) > *b*-axis ($0.1456 \times 10^{-5}$ W m$^{-1}$K$^{-1}$). While for n-type it changes to *a*-axis (0.0139 W m$^{-1}$K$^{-1}$) > *c*-axis (0.0042 W m$^{-1}$K$^{-1}$) > *b*-axis ($0.0029 \times 10^{-5}$ W m$^{-1}$K$^{-1}$). At 600 K, the values change to 0.0231 W m$^{-1}$K$^{-1}$,0.0018 W m$^{-1}$K$^{-1}$,$0.0686 \times 10^{-5}$ W m$^{-1}$K$^{-1}$ for p-type system. The electronic thermal conductivity is strongly correlated with electrical conductivity.

### 3.6. Thermoelectric Properties

The coupling between the $S$ and $\sigma$ is expressed through the power factor. **Figure 8 (a, b)** presents the carrier-concentration-dependent power factor for both doping concentration of $CuBiSeI_2$ at 300 K and 600 K. Both doping regimes exhibit pronounced directional anisotropy, following the hierarchy c-axis > a-axis > b-axis for *p*-type doping and a-axis > c-axis > b-axis for *n*-type doping. The transport along the *b*-axis remains negligible across the entire carrier concentration and temperature range. Along the dominant transport directions, the power factor (PF) rises with increasing carrier concentration to a distinct optimum before declining at higher carrier concentration. For *p*-type $CuBiSeI_2$, the *c*-axis *PF* reaches optimum peak values of 2.42 mW $m^{-1}$ $K^{-1}$ and 2.55 mW $m^{-1}$ $K^{-1}$ at 300 and 600 K respectively. whereas for the *n*-type system, the *a*-axis PF attains 1.34 mW $m^{-1}$ $K^{-1}$ and 1.53 mW $m^{-1}$ $K^{-1}$ at 300 and 600 K respectively. For a consistent comparison across all three crystallographic axes, the directional dependent *PF* values at a representative of $n = 1 \times 10^{19}\ \mathrm{cm}^{-3}$ at 300 and 600 K are compiled in **Table S3**. Overall, *p*-type $CuBiSeI_2$ shows superior performance than the *n*-type system, reflecting a more favorable balance between $S$ and $\sigma$. Furthermore, the crossover between the 300 K and 600 K along with the peak height anomaly observed at high carrier concentration, can be attributed to bipolar conduction, a characteristic feature of narrow-bandgap semiconductors.[56]

The dimensionless thermoelectric figure of merit ($zT$) is evaluated by combining the calculated electronic and phonon transport properties as a function of carrier concentration for both doping conduction at 300 K and 600 K, as presented in **Figure 8(c, d)**. Across all the crystallographic axis, $zT$ rises with increasing carrier concentration. Consistent with the power factor trends, $zT$ is highly anisotropic, following the order *c*-axis > *a*-axis > *b*-axis for p-type and *a*-axis > *c*-axis > *b*-axis for n-type materials. For p-type $CuBiSeI_2$, the *c*-axis exhibit higher performance, with optimum $zT$ increasing from 1.46 (300 K) to 3.49 (600 K) and n-type system displaying higher performance along *a*-axis, where optimum $zT$ increases from 0.93 (300 K) to 2.98 (600 K). Although bipolar conduction is observed in the power factor, $zT$ increases primarily at 600 K under both regime with *p*-type doping maintaining the higher performance. This enhancement is driven by the ultra-low lattice thermal conductivity of $CuBiSeI_2$ at elevated temperatures, governed by strong phonon–phonon scattering. The achieved peak directional $zT$ values surpass those of several structurally related chalcohalides and oxychalcogenides, including $CuBiSCl_2$ (1.57 at 700 K), $CuBiSeCl_2$ (0.57 at 600 K), $CuBiSeBr_2$ (1.06 at 600 K), and BiCuSeO (0.70 at 773 K). The coexistence of Cu and Bi within this mixed anion chalcohalide lattice thus provides an effective route to achieve “phonon-glass electron-crystal” behavior.

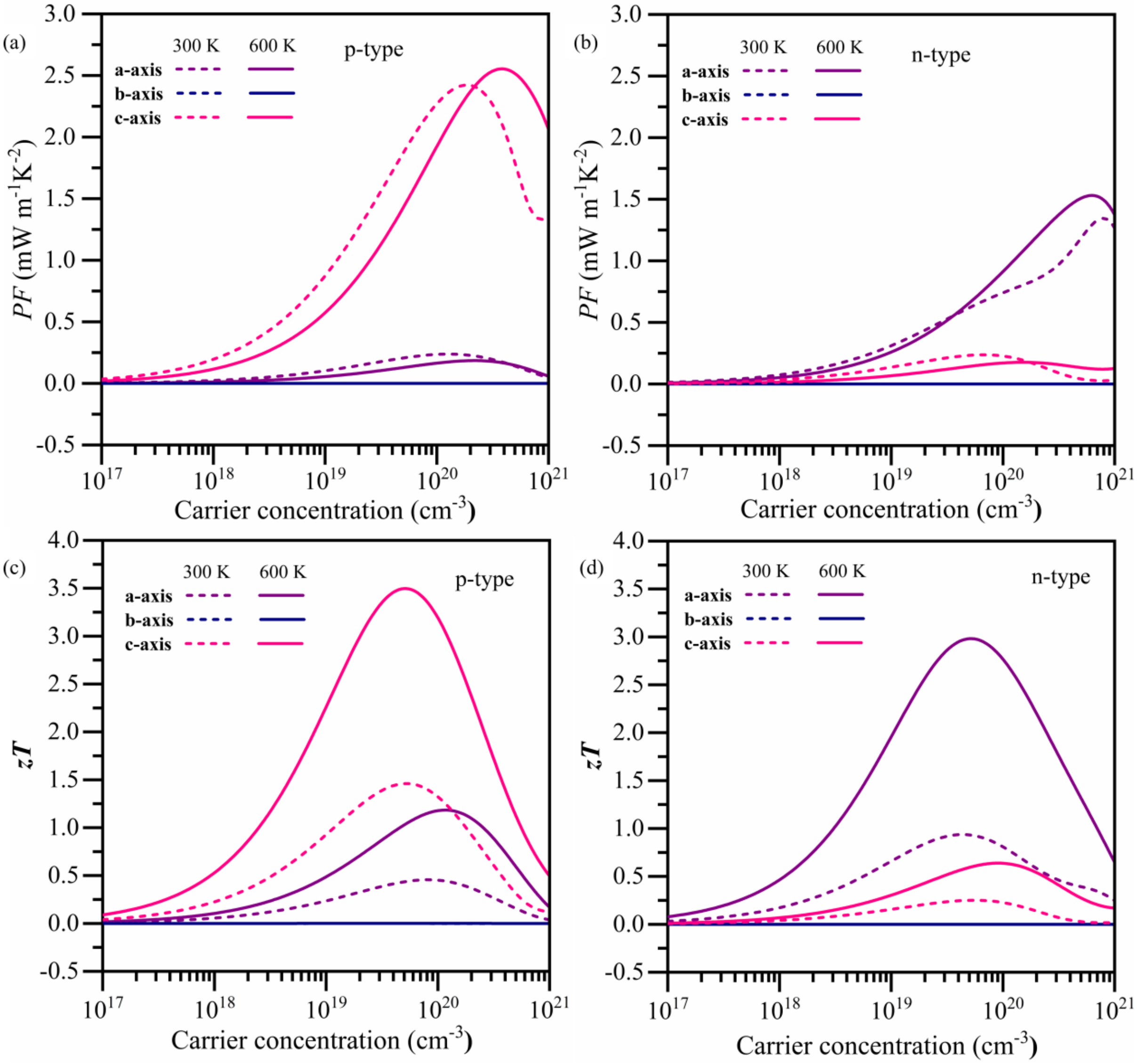

**Figure 8.** Carrier concentration-dependent **(a, b)** power factor and **(c, d)** Figure of merit for p- and n-type $CuBiSeI_2$.

## 4. Conclusion

In summary, $CuBiSeI_2$ is a potential candidate for ultra-low lattice thermal conductivity and strong potential for TE applications. Its crystal structure shows clear anisotropic bonding, with alternating distorted $CuSe_2I_4$ octahedra and $BiSe_2I_2$ polyhedral along the *c*-axis. This mixed bonding environment strengthens phonon scattering and helps reduce heat transport. The bonding analysis confirms the presence of both strong and weak bonds, along with antibonding states near the Fermi level, which further soften the lattice. The negative formation energy and positive cohesive energy shows that the structure is energetically favorable and stable. Low phonon group velocities, large Grüneisen parameters, and flat optical branches together suppress phonon transport by shortening phonon lifetimes and mean free paths. As a result, glass-like thermal transport behaviour is observed in $CuBiSeI_2$, with an average ultra-low lattice thermal conductivity of 0.16 $W\ m^{-1}\ K^{-1}$. Furthermore, the weak Cu-I chain bonding leads to significant anisotropy thermal transport along the *b*-axis, yielding an ultra-low lattice thermal conductivity of 0.10 $W\ m^{-1}\ K^{-1}$ at 300 K. Despite this low $\kappa_L$ along the b-axis, p-type $CuBiSeI_2$ exhibits exceptional thermoelectric performance along the c-axis, attaining higher $zT$ peak values of 1.46 at 300 K and 3.49 at 600 K. This behaviour can be attributed to the strong Se-Cu-Se linear chains along *c*-axis, facilitating significant electron transport. Overall, this work demonstrates that heavy halogen substitution, weak Cu-I bonding, and band degeneracy provide an effective strategy to decouple electron and phonon transport, establishing a promising pathway toward high-efficiency thermoelectric devices.

## Author contributions

**Manivannan Saminathan**: writing – original draft, conceptualization, data curation, formal analysis, methodology, visualization; **Kowsalya Murugan**: Validation, Writing – review & editing; **Hern Kim**: Resources, Project administration, Data curation, Funding acquisition; **Kathirvel Venugopal**: Supervision, Conceptualization, Writing – review & editing, software.

### Conflict of interest

There are no conflicts to declare

### Acknowledgements

Author thanks High-Performance Computing Center, SRM Institute of Science and Technology and National Supercomputing Mission (NSM) providing PARAM shakti supercomputing facility at the Indian Institute of Technology (IIT) Madras for providing the computational support. This work was also supported by National Research Foundation (NRF) grants funded by the Ministry of Education (RS-2020-NR049576), Republic of Korea.

# <u>SUPPORTING INFORMATION</u>

# Strong lattice anharmonicity and band convergence driven p-type thermoelectric performance in layered $CuBiSeI_2$

Manivannan Saminathan[a], Kowsalya Murugan[b], Hern Kim[b], Kathirvel Venugopal [a, *]

[a]Department of Physics and Nanotechnology, SRM Institute of Science and Technology, Kattankulathur, Tamil Nadu, 603 203, India.

[b]Department of Energy Science and Technology, Environmental Waste Recycle Institute, Myongji University, Yongin, Gyeonggi-do 17058, Republic of Korea.

*Corresponding Author E-mail: kathirvv@srmist.edu.in

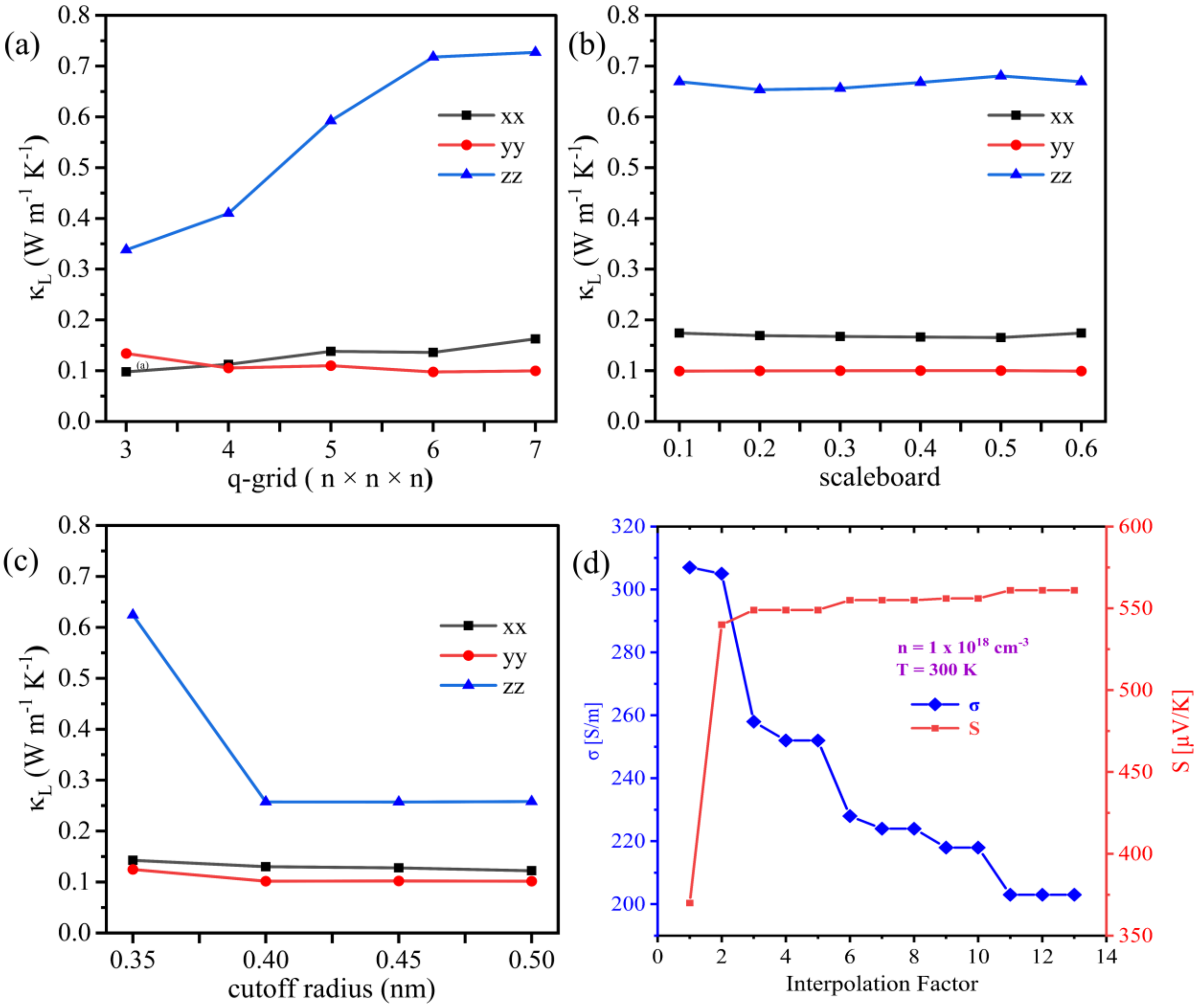

**Figure S1. (a, b, c)** ShengBTE – Convergence test of $κ_L$ with respect to **(a)** *q*-grid, **(b)** Scale board, and **(c)** cut-off radius, and **(d)** AMSET- Interpolation factor convergence test at fixed temperature and carrier concentration.

**Table S1**. Comparison of the calculated lattice parameter and bandgap of multi-anion chalcohalides.

| **Materials** | **Methodology** | **Lattice parameter (Å)** | | | **Band gap ($E_g$) (eV)** | **Reference** |
| --- | --- | --- | --- | --- | --- | --- |
| | | ***a*** | ***b*** | ***c*** | | |
| $CuBiSeI_2$ | HSE06+SOC | 4.18 | 13.70 | 9.56 | 1.18 | This work |
| $CuBiSCl_2$ | HSE06+SOC | 3.97 | 12.76 | 8.60 | 1.37 | Ref.[1] |
| $AgBiSeCl_2$ | HSE06+SOC | 4.07 | 14.17 | 8.69 | 1.72 | Ref.[2] |
| $Pb_2BiSeI_3$ | EXP. | 4.32 | 14.25 | 16.48 | 1.60 | Ref.[3] |
| $SnBi_2S_2I_3$ | EXP. | 4.28 | 14.12 | 16.41 | 1.22 | |

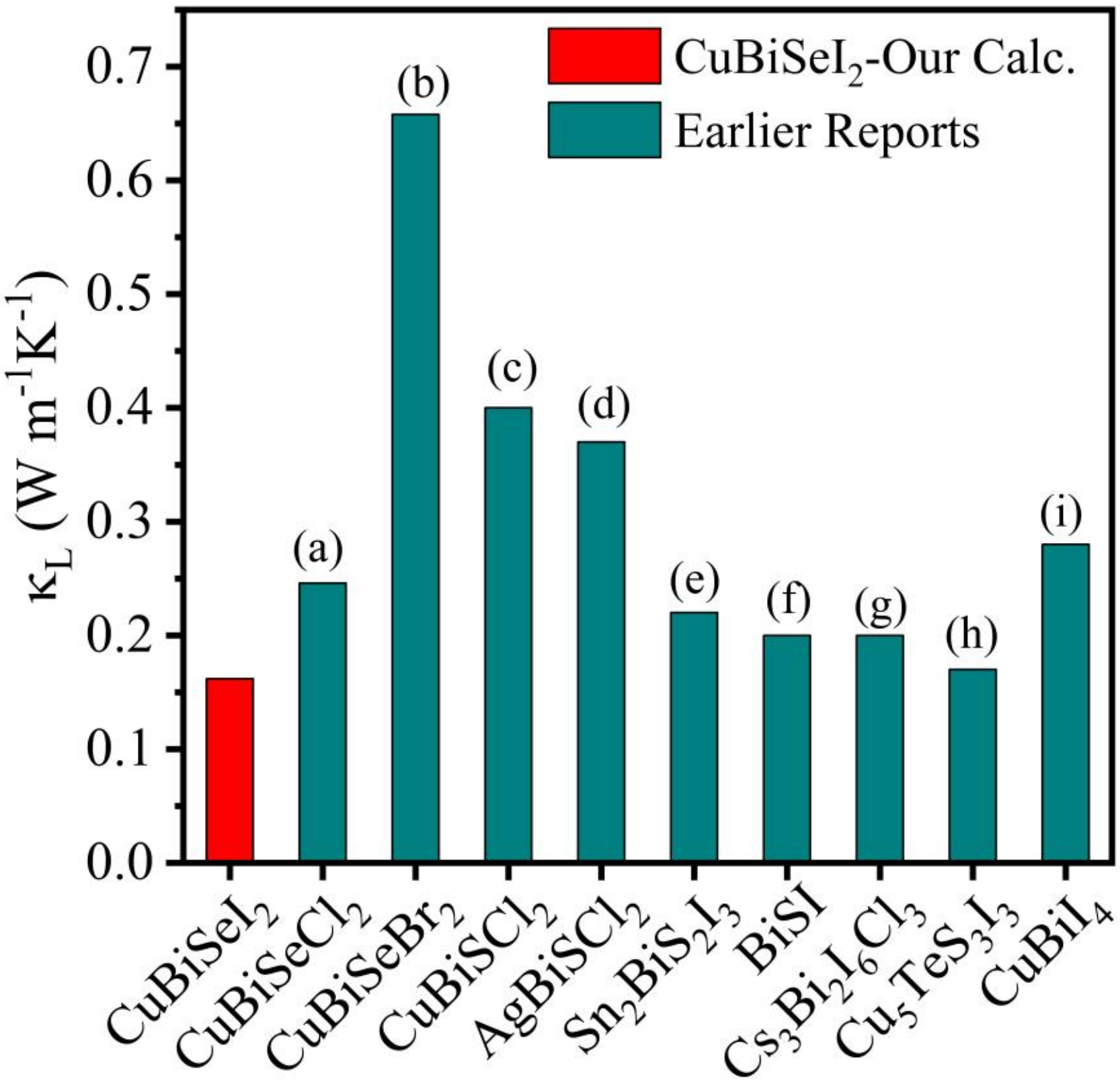

**Figure S2**. Comparing the lattice thermal conductivity of $CuBiSeI_2$ with the halide-based systems (a-i). [4–11]

**Table S2.** Calculated directional effective masses of electrons ($m_e^*$) and holes ($m_h^*$) in units of free electron mass ($m_0$) along high-symmetry paths ($k_x$, $k_y$, and $k_z$).

| **$CuBiSeI_2$** | **$k_x$ (Γ-X)** | **$k_y$ (Γ-Y)** | **$k_z$ (Γ-Z)** | This work |
| --- | --- | --- | --- | --- |
| $m_e^*$ | 0.734 | 0.672 | 1.282 | |
| $m_h^*$ | 1.871 | 1.198 | 0.413 | |
| **$CuBiSeCl_2$** | **$k_x$ (Y-X1)** | **$k_y$ (Y-Γ)** | **$k_z$ (Y-T)** | Ref. [12] |
| $m_e^*$ | 3 | 4.2 | 0.7 | |
| $m_h^*$ | 2.5 | 0.7 | 1.3 | |
| **$CuBiSCl_2$** | **$k_x$ (Y-X1)** | **$k_y$ (Y-Γ)** | **$k_z$ (Y-T)** | Ref. [12] |
| $m_e^*$ | 0.25 | 3 | 0.65 | |
| $m_h^*$ | 2.9 | 0.75 | 1.1 | |

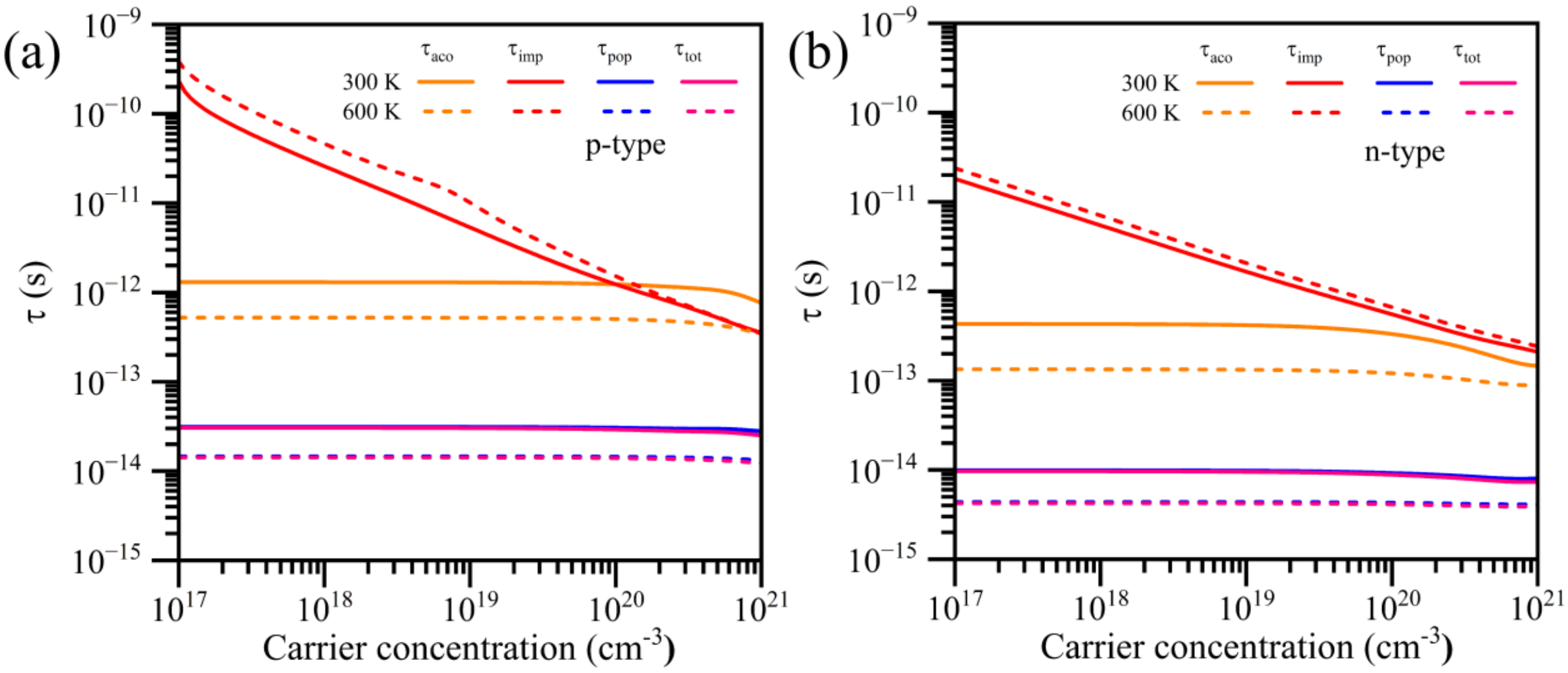

**Figure S3.** Carrier relaxation time of (a) p-type and (b) n-type under different scattering mechanisms.

**Table S3.** Temperature-dependent electrical conductivity, Seebeck coefficient, electronic thermal conductivity, power factor, and $zT$ of p- and n-type $CuBiSeI_2$ along different direction. All the values are noted at $n = 1 \times 10^{19}$ $cm^{-3}$.

| **Transport properties** | **Direction** | **p-type** | | **n-type** | |
| --- | --- | --- | --- | --- | --- |
| | | **300 K** | **600 K** | **300 K** | **600 K** |
| $\boldsymbol{\sigma}$ **(S** $\mathbf{m^{-1}}$**)** | *a*-axis | 689.374 | 274.744 | 2323.325 | 1146.962 |
| | *b*-axis | 0.895 | 0.179 | 0.010 | 0.002 |
| | *c*-axis | 5349.212 | 2555.874 | 1166.753 | 394.029 |
| $\boldsymbol{S}$ <br> $\mathbf{(\boldsymbol{\mu} V\ K^{-1})}$ | *a*-axis | 386.364 | 447.863 | -366.319 | -475.548 |
| | *b*-axis | 298.499 | 364.862 | -288.762 | -395.275 |
| | *c*-axis | 404.059 | 473.755 | -342.059 | -412.532 |
| $\boldsymbol{\kappa_e}$ <br> $\mathbf{(W\ m^{-1}\ K^{-1})}$ | *a*-axis | $0.285 \times 10^{-2}$ | $0.180 \times 10^{-2}$ | $1.396 \times 10^{-2}$ | $1.337 \times 10^{-2}$ |
| | *b*-axis | $145.672 \times 10^{-8}$ | $68.614 \times 10^{-8}$ | $2.951 \times 10^{-8}$ | $2.790 \times 10^{-8}$ |
| | *c*-axis | $2.526 \times 10^{-2}$ | $2.312 \times 10^{-2}$ | $0.429 \times 10^{-2}$ | $0.313 \times 10^{-2}$ |
| $\boldsymbol{PF}$ $\mathbf{(mW\ m^{-1}\ K^{-2})}$ | *a*-axis | 0.102 | 0.055 | 0.311 | 0.259 |
| | *b*-axis | $7.957 \times 10^{-5}$ | $2.319 \times 10^{-5}$ | $0.085 \times 10^{-5}$ | $0.040 \times 10^{-5}$ |
| | *c*-axis | 0.873 | 0.573 | 0.136 | 0.067 |
| $\boldsymbol{zT}$ | *a*-axis | 0.236 | 0.486 | 0.659 | 1.957 |
| | *b*-axis | $2.342 \times 10^{-4}$ | $2.777 \times 10^{-4}$ | $0.025 \times 10^{-4}$ | $0.047 \times 10^{-4}$ |
| | *c*-axis | 0.927 | 2.260 | 0.156 | 0.304 |